\pdfoutput=1
\documentclass[conference,9pt]{IEEEtran}

\usepackage{algpseudocode}
\algtext*{EndWhile}
\algtext*{EndIf}
\algtext*{EndFor}
\algtext*{EndProcedure}
\usepackage{amsmath}
\usepackage{amssymb}
\usepackage{array}
\usepackage{algorithm}
\usepackage{bm}
\usepackage[bookmarks=false, hidelinks]{hyperref}
\usepackage[noadjust]{cite} 
\usepackage[font=small]{caption}
\usepackage{color}
\usepackage{comment}
\usepackage{dblfloatfix}
\usepackage[inline]{enumitem}
\usepackage{epsfig}
\usepackage{etoolbox}
\usepackage{fancybox}
\usepackage{float}
\usepackage{fixltx2e}
\usepackage{graphicx}
\usepackage{listings}
\usepackage{mathrsfs}
\usepackage{multirow}
\usepackage{multicol}
\usepackage{pifont}
\usepackage{placeins}
\usepackage{rotating}
\usepackage{setspace}
\usepackage{soul}
\usepackage[hang, tight]{subfigure}
\usepackage{threeparttable}
\usepackage{times}
\usepackage{url}
\usepackage{upgreek}
\usepackage{verbatim}
\usepackage{wrapfig}
\usepackage[usenames,dvipsnames]{xcolor}
\usepackage{authblk}
\usepackage[]{siunitx}
\usepackage[super]{nth}
\usepackage{tabularx}
\usepackage{supertabular}
\usepackage{tikz}
\usepackage{bbm}
\usepackage{blindtext}
\usepackage{booktabs}
\usepackage[capitalise,nameinlink]{cleveref}
\usepackage{balance}

\usepackage{bbding}
\usepackage{xcolor}
\usepackage{colortbl}
\usepackage{makecell}

\newcommand{\designid}[1]{\raisebox{-0.2ex}[0pt][0pt]{\tikz[baseline=(n.base), scale=0.75, transform shape]{\node[circle, draw, line width=0.45pt, inner sep=0pt, minimum size=1.25em, font=\small\bfseries] (n) {#1};}}}

\begin{document}

\title{SEED: \underline{S}tate-of-the-Art CPU Hardware Pr\underline{e}fetcher \underline{E}volution through Agentic \underline{D}esign}

\author[]{ \fontsize{11}{11}\selectfont Buqing Xu, Mengming Li, Zhicheng Guo, and Zhiyao Xie\textsuperscript{*}\vspace{-6pt}}

\affil[]{\fontsize{10}{10}\selectfont Hong Kong University of Science and Technology\vspace{-7pt}}

\affil[]{ \{bxuax, mengming.li, zguobx\}@connect.ust.hk, eezhiyao@ust.hk\vspace{-12pt}}

\maketitle

\begingroup\renewcommand\thefootnote{*}
\footnotetext{Corresponding Author}
\endgroup

\begin{abstract}
Hardware prefetchers improve CPU performance by fetching data before it is needed, reducing memory stalls.
Designing effective prefetchers requires careful choices in pattern learning, metadata management, and request generation.
Traditional manual design relies on extensive expert effort, while existing agentic approaches provide limited guidance for prefetcher evolution or rely on impractical additions of prefetching engines. \looseness=-1

We propose SEED, an agentic framework that evolves the existing state-of-the-art hardware prefetchers using interpretable execution evidence.
SEED combines per-instruction execution metrics with memory access patterns and uses clustering to select representative instructions and traces.
Guided by this evidence and design history, agents propose changes along four predefined directions: Pattern, Trigger, Metadata, and Feedback.
SEED evaluates four candidates through simulation in each iteration and retains the best design if performance improves.
We evaluate SEED on six systems built from five SOTA prefetchers: Triangel, Berti, BertiGO, Alecto, and Pythia.
SEED evolves prefetchers using only SPEC CPU2006, and the resulting designs achieve 4.15\%--16.75\% geometric mean IPC speedups over their initial designs across SPEC CPU2006, SPEC CPU2017, and GAP, demonstrating generalization to unseen workloads. \looseness=-1
\end{abstract}
\section{Introduction}
Hardware prefetchers in CPUs can reduce memory stalls by fetching data before it is needed~\cite{wulf1995hitting, vanderwiel2000data,baer1991effective}. As memory latency remains a major performance bottleneck, hardware prefetching plays a critical role in improving CPU performance.
The effectiveness of prefetchers depends on which patterns they learn, how they maintain prediction state in metadata, and how they issue prefetching requests. 
Traditionally, computer architects improve hardware prefetchers by identifying limitations in existing designs and proposing new mechanisms.
However, this process heavily relies on architects' experience and repeated manual effort, such as analyzing memory traces to identify opportunities for improvement. This limits the exploration of new mechanisms and further performance improvements in state-of-the-art (SOTA) hardware prefetchers. \looseness=-1

\begin{figure}[t]
    \centering
    \includegraphics[width=1\linewidth]{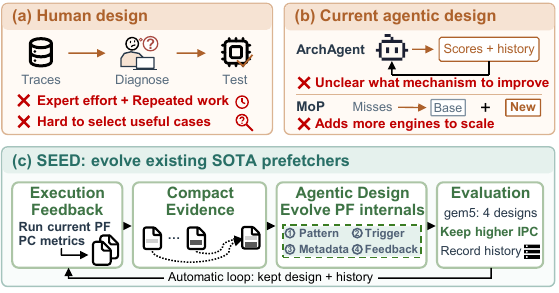}
    \vspace{-.2in}
    \caption{Motivation and overview of SEED.
    Human-based prefetcher design requires expert diagnosis and repeated testing, while existing agentic approaches provide limited execution evidence or add new prefetching engines.
    SEED instead evolves existing SOTA prefetchers through four stages: Execution Feedback, Compact Evidence, Agentic Design, and Evaluation. \looseness=-1}
    \vspace{-.1in}
    \label{fig:introoverview}
\end{figure}

\textbf{Limitations of human-based prefetcher design.}
As shown in~\cref{fig:introoverview}(a), traditional prefetcher design relies on expert diagnosis and manual effort~\cite{pugsley_sandbox_2014, bakhshalipour_bingo_2019, bera_dspatch_2019, jiang_merging_2022, duong2026streamlined}, making it difficult to identify which problems deserve attention.
We discuss these limitations below. \looseness=-1

\emph{(1) Heavy reliance on expert diagnosis and manual effort.}
Cache misses can be grouped by the program counter (PC) of their load instructions.
After identifying misses not covered by the current prefetcher, architects must diagnose their causes and decide which mechanisms to modify.
For example, in a temporal prefetcher, a cache miss may result from an address correlation that was not learned, useful metadata that was evicted, or a prefetch that arrived too late.
These cases require different fixes.
Architects must therefore inspect memory traces and implementation details, develop hypotheses, and validate changes through simulation.
Repeating this process across PCs, workloads, and design iterations requires substantial expertise and manual effort, limiting the further evolution of SOTA hardware prefetchers. \looseness=-1

\emph{(2) Difficulty in identifying representative problems for improvement.}
Real workloads contain many PCs with different memory access patterns~\cite{ayers2020classifying}, making it difficult to determine which problems deserve attention. A PC with many cache misses may not have patterns that the target prefetcher can exploit, while a PC with clear patterns may already be well covered.
For example, Singh et al. found that Berti~\cite{navarro-torres_berti_2022} missed some patterns due to limited execution context, while also wasting resources on redundant prefetch requests. They developed BertiGO~\cite{singh2026pushing}, a winner of the Fourth Data Prefetching Championship (DPC-4), to address these different problems. This illustrates the need to examine both memory access patterns and the current prefetcher's behavior. However, identifying representative problems across many PCs and workloads remains challenging.

To address these limitations, large language model (LLM) agents have emerged to automate computer architecture design.
Latest preprints~\cite{gupta2026archagent,gonzalez2026archagent,sun2026prefetchers} have explored agentic approaches to cache replacement and hardware prefetching.

\textbf{Limitations of current agentic prefetcher design frameworks.}
However, existing agentic prefetcher design frameworks still face two limitations, as illustrated in~\cref{fig:introoverview}(b): unclear guidance on which mechanisms to improve and reliance on adding more prefetching engines.
These limitations make it difficult to efficiently evolve the existing SOTA hardware prefetchers.
We discuss them below. \looseness=-1

\begin{figure*}[t]
    \vspace{-.22in}
    \centering
    \includegraphics[width=1\linewidth]{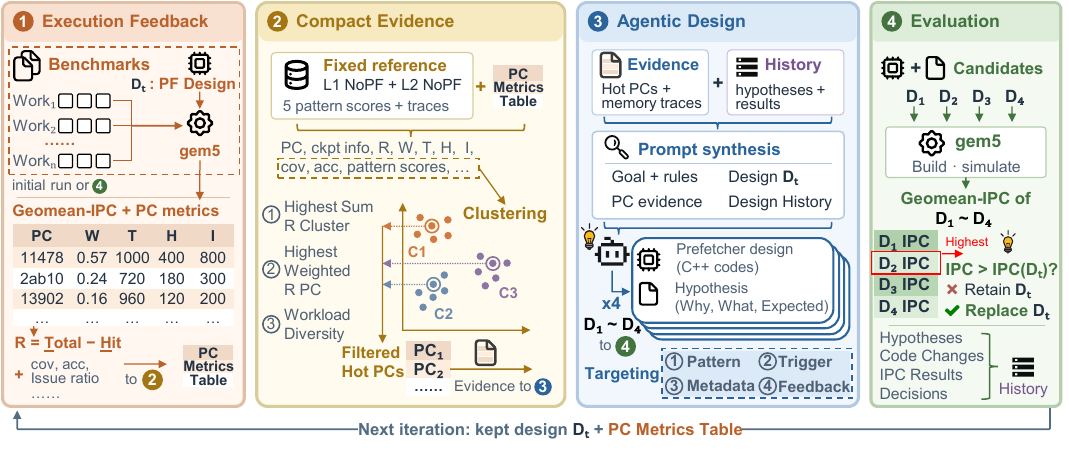}
    \vspace{-.25in}
    \caption{Overview of the iterative prefetcher design evolution workflow.~\ding{172} \textbf{Execution Feedback:} Benchmark runs collect IPC and runtime evidence to construct a PC metrics table.~\ding{173} \textbf{Compact Evidence:} PC entries are combined with fixed-reference patterns, clustered, and filtered to select representative hot PCs.~\ding{174} \textbf{Agentic Design:} Selected evidence and design history are combined into prompts to generate four candidate prefetcher designs.~\ding{175} \textbf{Evaluation:} Candidates are evaluated using gem5. The best design is retained if it improves IPC, and all results are recorded for future iterations. \looseness=-1}
    \label{fig:DesignWorkflow}
    \vspace{-.15in}
\end{figure*}

\emph{(1) Unclear guidance on which mechanisms to improve.}
Existing agentic approaches provide limited interpretable guidance on which internal prefetcher mechanisms need improvement.
ArchAgent~\cite{gupta2026archagent} uses LLM agents to evolve cache replacement policies with simulation feedback.
ArchAgent v2~\cite{gonzalez2026archagent} extends this approach to multilevel prefetchers.
However, such LLM agents mainly judge whether a candidate improves performance, without directly identifying which PCs and memory access patterns remain poorly handled by the current prefetcher.
Without this detailed evidence, agents have limited guidance on which mechanisms should be improved and why.

\emph{(2) Limited practicality of adding more prefetching engines.}
MoP~\cite{sun2026prefetchers} relies on adding specialized prefetching engines to address remaining misses, which is impractical for systems that already integrate multiple prefetchers.
As a result, its final design contains 17 prefetching engines.
However, modern designs, such as DOL~\cite{kondguli2018division}, IPCP~\cite{pakalapati_bouquet_2020}, and Alecto~\cite{li2025integrating}, already combine multiple specialized prefetchers.
Adding more engines introduces additional hardware overhead and coordination challenges~\cite{ebrahimi2009coordinated}.
As demonstrated by Alecto~\cite{li2025integrating}, poor prefetcher selection and request allocation can cause resource conflicts and reduce performance.
Thus, relying on additional engines is difficult to scale and does not directly improve existing prefetcher mechanisms. \looseness=-1

\textbf{Our approach.}
To address these limitations, we propose \textbf{SEED}, an agentic evolution framework that uses execution evidence to improve the internal mechanisms of existing SOTA hardware prefetchers.
Unlike ArchAgent v2~\cite{gonzalez2026archagent}, which mainly relies on limited interpretable evidence to guide evolution, SEED provides concrete evidence by using per-PC execution metrics to reveal clear patterns that the current prefetcher fails to capture.
This provides clear evidence for agents to identify problems and propose targeted mechanism changes.
Across six systems built from SOTA prefetchers, SEED improves all initial designs and outperforms the ArchAgent v2 (shown in Section~\ref{sec:performance}).
Unlike MoP~\cite{sun2026prefetchers}, which adds more prefetching engines to cover remaining misses, SEED directly improves the internal mechanisms of existing SOTA prefetchers.
By identifying specific access patterns and potential mechanisms, SEED evolves the original prefetchers rather than expanding the system with more engines.
SEED discovers designs that achieve strong performance gains across SPEC CPU2006~\cite{henning2006spec}, SPEC CPU2017~\cite{spec2017}, and GAP~\cite{beamer2015gap}.
Since SEED uses only SPEC CPU2006 during evolution, these results demonstrate its generalization to unseen workloads.

\cref{fig:introoverview}(c) illustrates the four stages of SEED.
\emph{(1) Execution Feedback.}
SEED simulates the current design and collects per-PC metrics, including coverage, accuracy, and misses.
\emph{(2) Compact Evidence.}
The framework combines these metrics with reference access patterns and uses clustering to select representative PCs and their traces. This evidence can help agents identify patterns that the current prefetcher fails to handle.
\emph{(3) Agentic Design.}
Using the selected evidence and design history, agents propose changes to the existing prefetcher along four predefined directions: Pattern, Trigger, Metadata, and Feedback. These directions help agents turn observed cache misses into specific changes to existing prefetchers.
\emph{(4) Evaluation.}
SEED evaluates candidate designs through simulation and retains the best candidate if it improves performance.
The retained design and evaluation results guide the next iteration.
Our contributions are summarized as follows:

\begin{itemize}
    \item \textbf{Agentic evolution framework.}
    We propose SEED, an agentic framework that uses clear and interpretable execution evidence to guide the evolution of existing SOTA hardware prefetchers.
    It explores improvements along four predefined design directions and iteratively refines the prefetcher using simulation feedback. \looseness=-1

    \item \textbf{Analysis of SEED-evolved prefetcher mechanisms.}
    We present a case study of a prefetcher system evolved from a SOTA system combining Alecto~\cite{li2025integrating} and Triangel~\cite{ainsworth_triangel_2024}.
    The case study shows how SEED improves existing prefetcher mechanisms without adding new engines. \looseness=-1

    \item \textbf{Performance evaluation and generalization.}
    We evaluate SEED on six systems built from five SOTA prefetchers.
    Designs evolved on SPEC CPU2006~\cite{henning2006spec} achieve performance gains across SPEC CPU2017~\cite{spec2017} and GAP~\cite{beamer2015gap} without further evolution, demonstrating generalization to unseen workloads. \looseness=-1
\end{itemize}

\section{Design Workflow}
\label{sec:design_workflow}
\cref{fig:DesignWorkflow} illustrates SEED's four-stage prefetcher evolution workflow.
Each iteration seeks to improve the current prefetcher design through four stages:
\textbf{\ding{172} Execution Feedback:} SEED evaluates the current prefetcher design $D_t$ (initial or best retained design) on selected benchmarks using gem5~\cite{binkert2011gem5} and collects geometric-mean IPC and per-PC metrics.
\textbf{\ding{173} Compact Evidence:} It combines these metrics with pattern scores and traces from a fixed reference, clusters PCs with similar behavior, and selects representative evidence.
\textbf{\ding{174} Agentic Design:} The agent uses the selected PC evidence and design history to generate four candidate designs ($D_1$$\sim$$D_4$) with corresponding hypotheses.
\textbf{\ding{175} Evaluation:} SEED builds and simulates all four candidates using gem5~\cite{binkert2011gem5} and measures their geometric-mean IPC.
The candidate with the highest geometric-mean IPC among $D_1$$\sim$$D_4$ replaces $D_t$ if its IPC is higher than that of $D_t$, while $D_t$ is retained otherwise.
The evaluation results and decisions are recorded in the design history, and the retained design enters the next iteration.

\begin{table}[t]
\vspace{-.25in}
\centering
\caption{Per-PC metrics used for clustering.}
\label{tab:pc_metrics}
\vspace{-.08in}
\footnotesize
\setlength{\tabcolsep}{3pt}
\renewcommand{\arraystretch}{0.9}
\begin{tabularx}{\columnwidth}{@{}p{0.62in}lX@{}}
\toprule
Source & Feature & Calculation or Description\\
\midrule
\multirow{7}{*}{\shortstack[l]{From\\Execution}}
& Coverage & $H/T$ \\
& Accuracy & $H/I$ \\
& Issue ratio & $I/T$ \\
& Overprefetch & $(I-H)/T$ \\
& Residual share & $R/A$ ($A$ is the sum of $T$ across all PCs in the same checkpoint.)\\
& Total share & $T/A$ \\
& Log residual & $\ln(1+R)$ \\
\midrule
\multirow{6}{*}{\shortstack[l]{From\\Reference}}
& Temporal score& Repeated address pairs: $1,3,1,3,1,3$ \\
& Stride score& Fixed jumps: $1,5,9,13$ \\
& Stream score& Adjacent lines: $1,2,3,4$ \\
& Variable delta score & Predictable changes in address steps: $1,3,6,8,11,13$ ($+2,+3$ alternating) \\
& Region spatial score& Same offsets: $(0,2,5)$ vs. $(64,66,69)$ \\
\bottomrule
\end{tabularx}
\parbox{\columnwidth}{\scriptsize
}
\vspace{-.25in}
\end{table}

\subsection{Execution Feedback (Stage~\ding{172})}
\label{sec:feedback}
The \emph{Execution Feedback} stage evaluates the prefetcher design $D_t$ (initial or best retained design) and produces
a \textbf{PC Metrics Table} that contains checkpoint information and metrics for each PC.
We use SimPoint~\cite{sherwood2002automatically} to select representative checkpoints for each workload.
We simulate $D_t$ on these checkpoints using gem5 to collect geometric-mean IPC and per-PC metrics.
For each memory instruction PC, we collect three metrics, denoted by $T$, $H$, and $I$ in~\cref{fig:DesignWorkflow}.
$T$ counts memory accesses that either miss in the cache or hit on prefetched data.
$H$ counts memory accesses that hit prefetched cache lines, while $I$ counts the prefetch requests issued for that PC.
Each PC entry also includes the SimPoint weight $W$ of its checkpoint, which reflects the checkpoint's contribution to the workload.\looseness=-1

SEED uses the collected per-PC metrics to calculate additional metrics for subsequent analysis.
Among them, the remaining miss count $R = T - H$ measures the misses not covered by the current prefetcher, indicating the potential for further improvement.
Other prefetching metrics, such as coverage and accuracy, are also calculated to characterize the prefetching behavior of each PC.
In stage~\ding{173}, these metrics are used to cluster PCs and identify high-impact PCs.
Table~\ref{tab:pc_metrics} lists all metrics used for clustering in detail. \looseness=-1

\subsection{Compact Evidence (Stage~\ding{173})}
\label{sec:evidence}
The \emph{Compact Evidence} stage selects hot PCs from the PC Metrics Table produced in stage~\ding{172} to provide design evidence for stage~\ding{174}.
To guide this selection, SEED uses a fixed reference that describes the memory access patterns of individual PCs.
The reference is built offline by running benchmarks with all prefetchers disabled and recording the PC and accessed address of each memory access.
These traces are analyzed to compute five pattern scores for each PC, measuring how closely its address sequence follows different access patterns.
The scores are listed under \emph{From Reference} in Table~\ref{tab:pc_metrics}.
The five pattern scores are computed from cache line address sequences as follows, where a delta is the difference between two consecutive addresses accessed by the same PC:

\begin{itemize}
    \item \textbf{Temporal score:}
    Measures the fraction of consecutive address pairs that appear more than once. For $\langle1,3,5,1,3,5\rangle$, the pairs $(1,3)$ and $(3,5)$ each appear twice, giving a score of $4/5=0.8$.

    \item \textbf{Stride score:}
    Measures the fraction of deltas matching the most common step, excluding $0$ and $\pm1$. For $\langle1,5,9,13,15\rangle$, three of the four deltas are $+4$, giving a score of $3/4=0.75$.

    \item \textbf{Stream score:}
    Measures the fraction of dominant $+1$ or $-1$ steps among nonzero deltas, with a bonus of up to $0.15$ for consecutive steps in the same direction. For $\langle1,2,3,10,11\rangle$, three of the four deltas are $+1$, giving a score of $0.75+0.15=0.90$.

    \item \textbf{Variable delta score:}
    Measures how often different address steps follow a repeated order. For $\langle1,3,6,8,11,13,17\rangle$, the deltas are $\langle+2,+3,+2,+3,+2,+4\rangle$. Among the five adjacent delta pairs, four belong to the repeated transitions $(+2,+3)$ and $(+3,+2)$, giving a score of $4/5=0.8$.

    \item \textbf{Region spatial score:}
    Measures the similarity of accessed offsets across different memory regions. For each pair of regions, the score divides the number of shared offsets by the total number of distinct offsets. For example, $\{0,2,4\}$ and $\{0,2,5\}$ share two offsets $\{0,2\}$, while their union contains four offsets $\{0,2,4,5\}$, giving a score of $2/4=0.5$. The final score averages these ratios across sampled region pairs.
\end{itemize}

SEED combines the PC Metrics Table with fixed-reference pattern scores and filters PCs based on the initial prefetcher's target pattern, which remains fixed throughout evolution.
Only PCs with a target pattern score above $0.25$ are retained.
For example, temporal prefetcher evolution selects PCs with high temporal scores.
The filtered PCs are then grouped using centroid-based agglomerative clustering~\cite{lance1967general} on the metrics in Table~\ref{tab:pc_metrics}, repeatedly merging the closest clusters until their distance exceeds a threshold.
This groups PCs with similar prefetching behavior. \looseness=-1

After clustering, SEED selects hot PCs by remaining misses and workload diversity. Each PC is assigned a score $W \times R$, where $W$ is the normalized checkpoint weight and $R$ is the remaining miss count. The score of each cluster is the sum of its PCs' scores. It first selects the two highest-scoring clusters, then selects additional clusters across workloads to maintain diversity. Finally, it selects representative PCs from these clusters, prioritizing those with higher weighted $R$. \looseness=-1

For the selected PCs, SEED extracts memory traces from the fixed reference and summarizes common addresses, deltas, and delta transitions. It also samples short access windows and miss records. These trace summaries, together with the selected PC metrics and raw trace paths, form the \textbf{Evidence} for stage~\ding{174}.

\begin{figure}[t]
    \vspace{-.25in}
    \centering
    \includegraphics[width=1\linewidth]{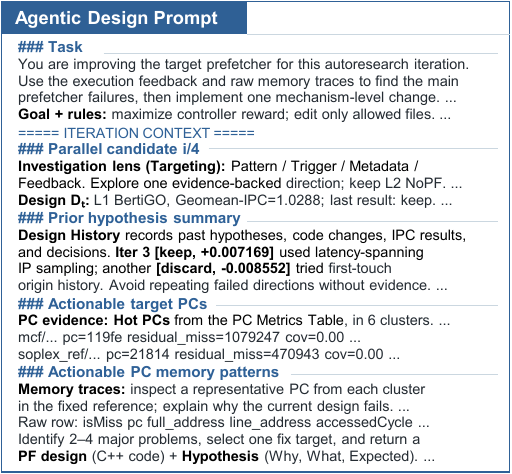}
    \vspace{-.2in}
    \caption{Overview of the agentic design prompt. The prompt provides the optimization goal, current design $D_t$, Hot PC evidence, and design history. Each candidate focuses on a different design target and generates a prefetcher modification with a supporting hypothesis.}
    \label{fig:prompt}
    \vspace{-.2in}
\end{figure}

\begin{table*}[t]
\vspace{-.23in}
\centering
\caption{Relative IPC speedup of SEED-evolved prefetchers over their initial SOTA prefetching system designs.}
\label{tab:design_results}
\vspace{-.08in}
\begin{threeparttable}
\small
\setlength{\tabcolsep}{3pt}
\renewcommand{\arraystretch}{0.9}
\setlength{\aboverulesep}{2.5pt}
\setlength{\belowrulesep}{2.5pt}

\begin{tabular*}{\textwidth}{@{\extracolsep{\fill}}c|lll||ccccc||rrrr@{}}
\toprule
\textbf{Design ID}
& \multicolumn{3}{c||}{\textbf{System Configuration}}
& \multicolumn{5}{c||}{\textbf{Target Pattern}}
& \multicolumn{4}{c}{\textbf{Speedup Gain}} \\
\midrule

&
\makecell[c]{\textbf{Initial}\\\textbf{L1D PF}}
& \makecell[c]{\textbf{Initial}\\\textbf{L2 PF}}
& \makecell[c]{\textbf{Design}\\\textbf{Target PF}}
& \textbf{Temporal}
& \textbf{Stream}
& \textbf{Stride}
& \makecell[c]{\textbf{Var.-}\\\textbf{delta}}
& \textbf{Spatial}
& \textbf{SPEC06}
& \textbf{SPEC17}
& \textbf{GAP}
& \textbf{Geomean} \\
\midrule

\designid{1} & Stride & Triangel & L2
& $\checkmark$ & & $\checkmark$ & &
& +9.23\% & +0.48\% & +7.76\%
& \textbf{+5.80\%} \\

\designid{2} & Berti & NoPF & L1D
& & $\checkmark$ & $\checkmark$ & $\checkmark$ & $\checkmark$
& +16.58\% & +9.80\% & +16.88\%
& \textbf{+14.41\%} \\

\designid{3} & BertiGO & NoPF & L1D
& & $\checkmark$ & $\checkmark$ & $\checkmark$ & $\checkmark$
& +19.87\% & +13.98\% & +16.58\%
& \textbf{+16.75\%} \\

\designid{4} & BertiGO & Pythia & L1D
& & $\checkmark$ & $\checkmark$ & $\checkmark$ & $\checkmark$
& +12.46\% & +6.56\% & +3.65\%
& \textbf{+7.36\%} \\

\designid{5} & Alecto & Triangel & L2
& $\checkmark$ & $\checkmark$ & $\checkmark$ & $\checkmark$ &
& +7.74\% & +3.52\% & +1.52\%
& \textbf{+4.15\%} \\

\designid{6} & Alecto & Triangel & L2 $\rightarrow$ L1D
& $\checkmark$ & $\checkmark$ & $\checkmark$ & $\checkmark$ &
& +11.05\% & +5.39\% & +1.08\%
& \textbf{+5.65\%} \\

\bottomrule
\end{tabular*}
\end{threeparttable}
\vspace{-.15in}
\end{table*}

\subsection{Agentic Design and Evaluation (Stages~\ding{174} and ~\ding{175})}
\label{sec:design_evaluation}
In stage~\ding{174}, SEED combines the evidence from stage~\ding{173}, including Hot PCs and their memory trace excerpts, with the history of previous design iterations to construct a shared prompt context.
~\cref{fig:prompt} shows the structure of the generated prompt, including the design goals and constraints, current design, selected PC evidence and memory traces, and relevant design history.
The prompt also requires the agent to identify major problems and produce a modified prefetcher design with a supporting hypothesis.
Based on this shared context, SEED creates four prompts, each specifying a different optimization direction.
Four agent instances then independently generate candidate designs $D_1$$\sim$$D_4$ in parallel.
The four directions are:

\begin{table}[!b]
\vspace{-.15in}
\centering
\caption{Simulation system configuration.}
\label{tab:sys_confg}
\vspace{-.1in}
\small
\renewcommand{\arraystretch}{0.8}

\begin{tabularx}{\columnwidth}{
@{}>{\bfseries\raggedright\arraybackslash}p{0.24\columnwidth}
@{\hspace{9pt}}
>{\raggedright\arraybackslash}X@{}
}
\toprule
Module & \textbf{Configuration} \\
\midrule

Core
& Fetch/Decode: 5/5; Issue/Commit: 10/10
\newline IQ/LQ/SQ/ROB: 120/85/90/288 \\
\addlinespace[4pt]

L1 I/D Cache
& 64KB, 4-way, 64B line; PLRU
\newline Tag/data latency: 4 cycles; 16 MSHRs \\
\addlinespace[4pt]

L2 Cache
& 512KB, 8-way, 64B line; PLRU
\newline Tag/data latency: 9 cycles; 32 MSHRs
\newline Mostly inclusive \\
\addlinespace[4pt]

L3 Cache
& 2MB, 16-way, 64B line
\newline Tag/data latency: 20 cycles; 36 MSHRs
\newline CHAR~\cite{chaudhuri2012introducing}, mostly exclusive \\
\addlinespace[4pt]

DRAM
& LPDDR5\_5500\_1x16\_BG\_BL32 \\

\bottomrule
\end{tabularx}
\end{table}

\begin{itemize}
    \item \textbf{Pattern.}
    Improve how the prefetcher learns access patterns and predicts future addresses. For a PC with alternating deltas of $+4$ and $+8$, a fixed stride predictor cannot capture this pattern. By tracking a short history of recent deltas, the prefetcher can recognize the repetition and predict $+4$ after $+8$.

    \item \textbf{Trigger.}
    Improve when prefetches are issued and how far ahead they look. Accurate predictions may still arrive too late when triggered by the immediately preceding access. For example, in a stream of cache lines $100, 101, 102, \ldots$, increasing the lookahead depth from one to two allows line $102$ to be prefetched upon accessing $100$, rather than waiting for $101$.
    
    \item \textbf{Metadata.}
    Improve how prediction metadata is learned, stored, and replaced. Frequent insertions may evict useful entries before their patterns are reused. For instance, a small reuse counter for each entry can help retain frequently accessed correlations while replacing entries that are rarely used.

    \item \textbf{Feedback.}
    Adjust prefetching based on the usefulness of prefetches. Some PCs may issue prefetches that are never used, wasting bandwidth and cache space. If only 10 out of 100 prefetched lines from a PC are used, a per-PC usefulness score can reduce its prefetch degree from four to one. \looseness=-1
\end{itemize}

Each candidate consists of a \textbf{Prefetcher Design} and a corresponding \textbf{Hypothesis}. The Prefetcher Design contains the C++ implementation of the prefetcher in gem5. The Hypothesis explains the motivation, key design changes, implementation details, and expected performance impact. \looseness=-1

After generating the four candidate designs, SEED enters stage~\ding{175} \emph{Evaluation}. Each candidate is built and simulated using gem5 to measure geometric-mean IPC. It selects the candidate with the highest IPC and compares it with the current design $D_t$. If the candidate achieves higher IPC, it replaces $D_t$; otherwise, $D_t$ is retained.
SEED records hypotheses, code changes, IPC results, and selection decisions in the design history. The retained $D_t$ and its PC Metrics Table are used in the next iteration. Throughout the process, the designer can monitor performance and progress and decide when to stop. \looseness=-1

\section{SEED-Evolved Prefetcher Overall Evaluation}
\label{sec:Evaluation}

\subsection{System Configuration}
We use gem5~\cite{binkert2011gem5} to evaluate the initial and evolved prefetcher designs. Table~\ref{tab:sys_confg} summarizes the simulated system configuration, which is similar to Triangel~\cite{ainsworth_triangel_2024}. All designs are evaluated under the same configuration for fair comparison. We use SimPoint~\cite{sherwood2002automatically} to select representative checkpoints for each workload. Each checkpoint consists of 100 million warm-up instructions followed by 100 million instructions for performance measurement. We calculate workload performance using the weighted average CPI across all checkpoints.
SEED uses OpenAI's GPT-6.1 Sol as the agent for prefetcher design, with reasoning effort set to high. The same model and reasoning effort are used across all evolution experiments.
SEED uses only SPEC CPU2006~\cite{henning2006spec} for evolution, including execution feedback collection, evidence selection, and candidate evaluation.
The evolved designs are then evaluated on SPEC CPU2017~\cite{spec2017} and GAP~\cite{beamer2015gap} without further evolution.
This allows us to evaluate the proposed designs' generalization to unseen workloads. \looseness=-1 

\subsection{SOTA Prefetcher Setup}
We evaluate our framework using multiple state-of-the-art hardware prefetchers with different prediction methods and target patterns.
Triangel~\cite{ainsworth_triangel_2024} is an L2 prefetcher that learns temporal relations between memory accesses.
Berti~\cite{navarro-torres_berti_2022}, developed from an earlier design presented at the DPC-3, predicts future accesses using timely local deltas.
BertiGO~\cite{singh2026pushing}, used in the winning submission to the DPC-4, improves Berti by filtering redundant prefetches and using instruction path information.
Pythia~\cite{bera2021pythia} uses online reinforcement learning to make prefetch decisions based on program context and feedback on prefetch quality.
Alecto~\cite{li2025integrating} combines multiple prefetchers and dynamically selects among them to handle stream, stride, and variable delta patterns. \looseness=-1

Table~\ref{tab:design_results} summarizes the six SOTA prefetching systems used as starting designs for SEED evolution.
These designs cover different prefetcher combinations, target patterns, and cache levels.
In particular, Design~\ding{175} uses the DPC-4 winning design with BertiGO at L1D and Pythia at L2, while Design~\ding{177} starts from our best-performing initial system with Alecto at L1D and Triangel at L2.
These two cases show how SEED identifies remaining limitations in strong SOTA prefetchers and further improves their designs.
The performance results are discussed in the following sections. \looseness=-1

\subsection{Performance}
\label{sec:performance}
\subsubsection{Overall Performance}
Table~\ref{tab:design_results} reports the performance gains of the six evolved designs over their initial designs.
The overall geometric-mean IPC speedup ranges from 4.15\% to 16.75\%.
BertiGO + NoPF achieves the highest gain of 16.75\%, followed by Berti + NoPF at 14.41\%.
For Alecto + Triangel, evolving Triangel at L2 achieves a 4.15\% gain, while further evolution of Alecto at L1D increases the gain to 5.65\%. \looseness=-1

All six evolved prefetcher systems achieve positive gains on both unseen benchmarks, ranging from 0.48\% to 13.98\% on SPEC CPU2017 and from 1.08\% to 16.88\% on GAP.
For Alecto + Triangel, further L1D evolution increases the SPEC CPU2006 and SPEC CPU2017 gains from 7.74\% to 11.05\% and from 3.52\% to 5.39\%, respectively, while the GAP gain slightly decreases from 1.52\% to 1.08\%.
These results demonstrate that SEED can improve different SOTA prefetching systems and generalize to unseen workloads. \looseness=-1

\subsubsection{Evolution Progress}
\begin{figure}[t]
    \vspace{-.25in}
    \centering
    \includegraphics[width=0.9\linewidth]{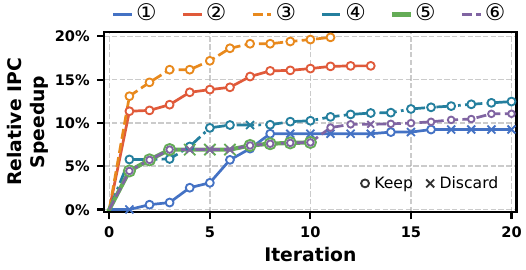}
    \vspace{-.1in}
    \caption{Relative IPC speedup during SEED evolution for the six designs in Table~\ref{tab:design_results}. Speedup is measured relative to each initial SOTA prefetching system on SPEC CPU2006. Circles indicate accepted designs, while crosses indicate discarded designs.}
    \label{fig:Iteration}
    \vspace{-.2in}
\end{figure}

~\cref{fig:Iteration} shows the relative IPC speedup during SEED evolution on SPEC CPU2006.
Berti + NoPF and BertiGO + NoPF achieve gains of 16.58\% and 19.87\%, respectively, while Stride + Triangel and BertiGO + Pythia reach 9.23\% and 12.46\%.
For Design~\ding{177}, SEED first evolves the L2 prefetcher Triangel and then switches to the L1D prefetcher Alecto for further improvement.
In particular, after Design~\ding{176} stops improving through L2 Triangel evolution at 7.74\%, Design~\ding{177} further evolves L1D Alecto, increasing the gain to 11.05\%.
This shows that SEED can further improve strong SOTA prefetching systems by evolving different prefetchers within the system. \looseness=-1

\begin{figure}[b]
    \vspace{-.2in}
    \centering
    \includegraphics[width=0.9\linewidth]{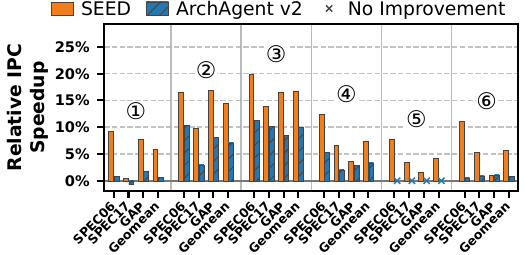}
    \caption{Relative IPC speedup of SEED and ArchAgent v2~\cite{gonzalez2026archagent} for six designs over the original SOTA prefetching system. Circled numbers correspond to the design IDs in Table~\ref{tab:design_results}, while crosses indicate failure to find an improved design.}
    \vspace{-.2in}
    \label{fig:withArchagent}
\end{figure}

\subsubsection{Comparison with ArchAgent v2}
\label{sec::comparsion_witharchagent}
~\cref{fig:withArchagent} compares SEED with ArchAgent v2~\cite{gonzalez2026archagent}, an agentic prefetcher design approach.
SEED consistently achieves higher geometric-mean IPC speedups across all designs.
For Design~\ding{176}, ArchAgent v2 fails to find an improved design, while SEED improves Triangel at L2.
These results demonstrate SEED's ability to identify and address remaining limitations in SOTA prefetchers through execution-guided evolution. \looseness=-1

\begin{table}[t]
\vspace{-.25in}
\centering
\caption{Additional storage overhead and token usage of SEED-evolved prefetchers.}
\vspace{-.05in}
\label{tab:storage-tokens-onecol}
\begingroup
\footnotesize
\setlength{\tabcolsep}{2pt}
\renewcommand{\arraystretch}{0.9}
\begin{tabular*}{\columnwidth}{@{\extracolsep{\fill}}lrrr@{}}
\toprule
\textbf{Design (target)} & \textbf{Rounds}
& \textbf{Storage (KB)} & \textbf{Tokens (M)} \\
\midrule
Stride + Triangel (L2) & 20 & 8.88 & 86.687 \\
Berti + NoPF (L1D) & 13 & 5.06 & 63.261 \\
BertiGO + NoPF (L1D) & 11 & 6.86 & 48.686 \\
BertiGO + Pythia (L1D) & 20 & 10.21 & 103.480 \\
Alecto + Triangel (L2) & 10 & 7.28 & 51.807 \\
Alecto + Triangel (L2$\rightarrow$L1D) & 20 & 8.93 & 92.977 \\
\bottomrule
\end{tabular*}
\endgroup
\vspace{-.15in}
\end{table}

\subsection{Overhead}
\subsubsection{Storage Overhead}
Table~\ref{tab:storage-tokens-onecol} summarizes the additional hardware storage required by the six evolved designs.
We estimate the storage overhead based on the number of entries and bits per entry in the added metadata structures.
The evolved designs introduce 5.06--10.21 KB of additional storage.
Berti + NoPF has the lowest overhead of 5.06 KB, while BertiGO + Pythia has the highest at 10.21 KB.
The additional storage mainly comes from new prediction tables and metadata used to learn and track memory access patterns.

\subsubsection{Evolution Cost}
We measure evolution cost using the total input and output tokens consumed by agents across all iterations.
As shown in Table~\ref{tab:storage-tokens-onecol}, the six designs consume 48.686--103.480 million tokens over 10--20 evolution rounds.
BertiGO + NoPF uses the fewest tokens, while BertiGO + Pythia uses the most.
Token usage also varies across designs with the same number of rounds due to differences in agent interactions. \looseness=-1

\section{SEED-Evolved Prefetcher Case Study}
We study Design~\ding{177} in Table~\ref{tab:design_results} to examine how SEED improves the SOTA prefetcher system. As shown in~\cref{fig:evolveddesign}, the design uses Alecto~\cite{li2025integrating} at L1D and Triangel~\cite{ainsworth_triangel_2024} at L2. Alecto combines multiple prefetchers to handle different access patterns. In our configuration, GS~\cite{pakalapati_bouquet_2020} detects streams, CS~\cite{pakalapati_bouquet_2020} predicts constant strides, and CPLX~\cite{pakalapati_bouquet_2020} predicts complex stride patterns. Triangel learns temporal address correlations to predict future accesses and uses sampling to improve accuracy and timeliness.
~\cref{fig:evolveddesign} illustrates the four mechanisms, with the original (blue) and evolved (green) prefetching logic on the left and example memory access patterns on the right.
The numbers represent cache line addresses, while signed arrow labels indicate address deltas between consecutive accesses.

The evolved design includes four representative changes covering all four of SEED's design directions:
(1) \emph{Pattern and Trigger}: using byte offset context to improve complex stride prediction and trigger earlier prefetches in Alecto;
(2) \emph{Pattern and Feedback}: using PC direction feedback to improve stream prediction in Alecto;
(3) \emph{Metadata}: encoding temporal correlations to improve metadata utilization in Triangel; and
(4) \emph{Pattern}: learning address delta patterns to predict accesses at new memory locations in Triangel.
We next analyze these changes, their performance gains, and storage overhead.

\subsection{Using byte offset context in complex stride prediction}
Alecto's CPLX prefetcher uses recent cache line address deltas to predict the next delta. It repeats this process to generate prefetch addresses. However, SEED finds that the same delta history may lead to different next accesses.
~\cref{fig:evolveddesign}(a) shows two example sequences from the same PC: $100,102,105,106$ and $200,202,205,211$. Both have the same recent deltas $(+2,+3)$, but their next deltas are $+1$ and $+6$, respectively. Their byte offsets at the current accesses are different: $b=8$ at line 105 and $b=40$ at line 205. \looseness=-1

To distinguish these cases, SEED adds a table that uses the PC, two recent address deltas, and the current byte offset to learn the next delta and its confidence. When the confidence is high, the table provides the first predicted delta. Otherwise, CPLX uses its original signature prediction. The selected delta updates the existing walker, which continues to generate later predictions using the original signature table. This change improves the first prediction while keeping the original CPLX prediction process.  \looseness=-1

\subsection{Using PC direction in stream prefetching}
\begin{figure}[t]
    \vspace{-.25in}
    \centering
    \includegraphics[width=1\linewidth]{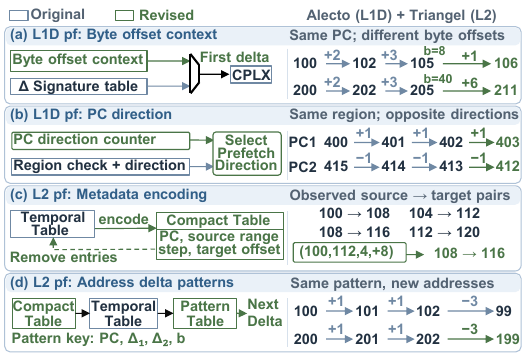}
    \vspace{-.2in}
    \caption{Four evolved mechanisms in Design~\ding{177}: (a) byte offset context, (b) per-PC stream direction, (c) compact temporal metadata encoding, and (d) address delta patterns.
    Numbers denote cache line addresses, signed arrow labels denote cache line deltas, and $b$ denotes the byte offset within a cache line. \looseness=-1}
    \vspace{-.2in}
    \label{fig:evolveddesign}
\end{figure}

Alecto's GS prefetcher uses region coverage to detect streams and determines the prefetch direction from the access history. However, different PCs may access the same region in opposite directions.~\cref{fig:evolveddesign}(b) shows an example where PC$_1$ accesses $400,401,402$, while PC$_2$ accesses $415,414,413$. Although both PCs access the same region, PC$_1$ moves forward while PC$_2$ moves backward. A shared region direction may produce incorrect prefetches for one of them. \looseness=-1

SEED adds a direction counter for each PC. Forward accesses increase the counter, backward accesses decrease it, and large address jumps reset it. The original region check still determines whether stream prefetching is enabled. Once enabled, a strong PC direction overrides the region direction, while a weak PC direction falls back to the original choice. In~\cref{fig:evolveddesign}(b), this allows PC$_1$ to predict 403 and PC$_2$ to predict 412. The modified design keeps the original region-based stream detection but selects the prefetch direction for each PC. \looseness=-1
\vspace{-.05in}

\begin{table}[b]
\vspace{-.1in}
\centering
\caption{Estimated storage overhead of the evolved prefetchers.}
\label{tab:evolved_storage}
\vspace{-.06in}
\small
\setlength{\tabcolsep}{4pt}
\renewcommand{\arraystretch}{0.8}
\begin{tabular*}{\columnwidth}{@{}l@{\extracolsep{\fill}}crc@{}}
\toprule
\textbf{Structure} & \textbf{Bits $\times$ Entries} &
\textbf{KB} & \textbf{Prefetcher} \\
\midrule
Byte Offset Context Table & $108 \times 100$ & 1.32 & Alecto \\
CPLX History State        & $82 \times 32$   & 0.32 & Alecto \\
PC Direction Counter      & $3 \times 32$    & 0.01 & Alecto \\
\midrule
Compact Table             & $173 \times 32$  & 0.68 & Triangel \\
Compact Training State    & $167 \times 128$ & 2.61 & Triangel \\
Pattern Table             & $207 \times 100$ & 2.53 & Triangel \\
Pattern Training State    & $120 \times 100$ & 1.46 & Triangel \\
\midrule
\multicolumn{2}{@{}l}{\textbf{Total}} &
\textbf{8.93} & \\
\bottomrule
\end{tabular*}
\end{table}

\subsection{Using a compact table in temporal metadata lookup}
Triangel stores learned temporal correlations as separate source and target address pairs. Even when multiple correlations follow the same pattern, each prediction requires a separate metadata lookup.~\cref{fig:evolveddesign}(c) shows four correlations: $100 \rightarrow 108$, $104 \rightarrow 112$, $108 \rightarrow 116$, and $112 \rightarrow 120$. All follow the same rule: sources increase by 4, and targets are 8 cache lines ahead.

SEED adds a compact table to encode these correlations using the PC, source range, step, and target offset. In this example, one entry $(100,112,4,+8)$ represents all four correlations. Once a compact table entry is formed, the corresponding entries are removed from the original temporal table, allowing it to store more distinct correlations. During prediction, a lookup at 108 directly predicts 116 using the compact table entry. This improves metadata table utilization and reduces repeated metadata lookups.
\vspace{-.05in}

\subsection{Using address delta patterns in temporal prediction}
Triangel learns correlations between absolute addresses, so a pattern learned at one location cannot be directly reused at another.~\cref{fig:evolveddesign}(d) shows an example where the same PC accesses $100,101,102,99$, following deltas $(+1,+1,-3)$. When a similar sequence $200,201,202$ appears elsewhere, Triangel may not have a learned target for 202. \looseness=-1

SEED adds a pattern table that uses the PC, two recent address deltas, and byte offset to learn the next delta. During prediction, the evolved Triangel first uses the compact table and the original temporal table to find the next address. If neither table finds a matching correlation, the pattern table is checked for a learned delta pattern. In this example, the learned pattern $(+1,+1) \rightarrow -3$ predicts 199 after accessing 202, even without a stored correlation for that address. This allows Triangel to reuse learned patterns at new memory locations. \looseness=-1
\vspace{-.08in}

\begin{figure}[t]
    \vspace{-.25in}
    \centering
    \includegraphics[width=0.9\linewidth]{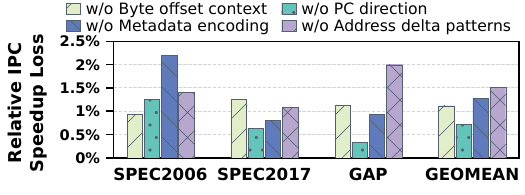}
    \vspace{-.1in}
    \caption{Relative IPC speedup loss after removing each of the four evolved mechanisms in SEED-evolved prefetchers.}
    \label{fig:evolved_ablation}
    \vspace{-.1in}
\end{figure}

\subsection{Performance ablation study}
~\cref{fig:evolved_ablation} shows the relative IPC speedup loss caused by removing each of the four evolved mechanisms.
Removing individual mechanisms reduces the overall geometric-mean IPC gain by 0.72\%--1.51\%.
Removing address delta patterns causes the largest loss, especially on GAP.
These results show that all four mechanisms contribute to the final performance gain. \looseness=-1
\vspace{-.05in}

\subsection{Storage Overhead}
Table~\ref{tab:evolved_storage} summarizes the additional storage overhead of the evolved prefetchers, totaling 8.93 KB (1.65 KB for Alecto and 7.28 KB for Triangel).
For Alecto, the Byte Offset Context Table uses 100 entries of 108 bits each to store the PC, recent deltas, byte offset, predicted delta, and confidence.
For Triangel, the Compact Table uses 32 entries of 173 bits each to encode temporal correlations, while the Pattern Table uses 100 entries of 207 bits each to store learned delta patterns and confidence.
The total also includes additional training state.
Overall, these structures incur modest storage overhead while improving metadata utilization and prediction capability. \looseness=-1

\section{Conclusion}
We propose SEED, an agentic framework that improves existing hardware prefetchers without adding new engines. SEED uses per-PC execution metrics, access patterns, and design history to guide mechanism changes. Across six SOTA prefetcher configurations, SEED achieves 4.15\%--16.75\% geometric mean speedups over the initial designs. The gains also extend to unseen workloads.
\section{Content Generated by AI}
OpenAI's GPT-6.1 Sol was used as the design agent in SEED to generate candidate prefetcher implementations and design hypotheses, as described in Section~\ref{sec:design_evaluation}.
The authors take full responsibility for the reported results.

\newpage
\balance
\bibliographystyle{IEEEtran}
\bibliography{main}
\end{document}